\pdfoutput=1

\documentclass{aa}

\usepackage{graphicx}
\usepackage{txfonts}
\usepackage{subcaption}
\usepackage{lscape}
\usepackage{placeins}

\usepackage{hyperref}
\usepackage{booktabs}
\usepackage[separate-uncertainty]{siunitx}
\usepackage{physics}

\usepackage[noabbrev,capitalize]{cleveref}
\usepackage{xspace}
\DeclareSIUnit{\MSun}{\ensuremath{M_\odot}}
\DeclareSIUnit{\Msun}{\ensuremath{M_\odot}}
\DeclareSIUnit{\Lsun}{\ensuremath{L_\odot}}
\DeclareSIUnit[quantity-product = ]\percent{\char`\%}
\newcommand{\LCDM}{$\Lambda$CDM\xspace}

\newcolumntype{L}[1]{>{\raggedright\let\newline\\\arraybackslash\hspace{0pt}}m{#1}}
\newcolumntype{C}[1]{>{\centering\let\newline\\\arraybackslash\hspace{0pt}}m{#1}}
\newcolumntype{R}[1]{>{\raggedleft\let\newline\\\arraybackslash\hspace{0pt}}m{#1}}

\DeclareSIUnit{\kpc}{kpc}
\DeclareSIUnit{\ckpc}{ckpc}
\DeclareSIUnit{\Mpc}{Mpc}
\DeclareSIUnit{\kms}{km\,s^{-1}}
\DeclareSIPrefix\micro{\ensuremath{\muup}}{-6}
\DeclareSIUnit{\uasyr}{\ensuremath{\muup}as\,yr^{-1}}
\DeclareSIUnit{\masyr}{mas\,yr^{-1}}
\DeclareSIUnit{\Gyr}{Gyr}
\newcommand{\vtan}{\ensuremath{v_{\rm tan}}\xspace}
\newcommand{\vrad}{\ensuremath{v_{\rm rad}}\xspace}

\let\linenumbers\nolinenumbers
\begin{document}

   \title{Why the Milky Way--M31 orbit is nearly radial}

   \author{Ewoud Wempe\inst{1}\corrauth{ewoudwempe@gmail.com} \and Chervin F. P. Laporte\inst{1,2,3,4}}

   \institute{LIRA, Observatoire de Paris, Universit\'e PSL, Sorbonne Universit\'e, Universit\'e Paris Cit\'e, CY Cergy Paris Universit\'e, CNRS, 92190 Meudon, France
   \and Institut de Ci\`encies del Cosmos (ICCUB), Universitat de Barcelona, Mart\'i i Franqu\`es 1, E-08028 Barcelona, Spain
   \and Institut d'Estudis Espacials de Catalunya (IEEC), E-08034 Barcelona, Spain
   \and Kavli IPMU (WPI), UTIAS, The University of Tokyo, Kashiwa, Chiba 277-8583, Japan}

   \date{Received \today}

\abstract{We infer the tangential velocity \vtan of M31 relative to the Milky Way (MW) from field-level \LCDM reconstructions of the Local Group (LG), constrained by the masses, positions and velocities of the two galaxies and by the velocities of isolated galaxies at \SIrange{1}{4}{\Mpc}. The reconstructions favour a nearly radial orbit, with $|\vtan|<\SI{51}{\kms}$ (68 per cent), also when including M33 or the Council of Giants. Physically, this arises because the quiet local Hubble flow implies a low-mass environment and a nearly axisymmetric surrounding sheet. The MW--M31 axis has lain within this sheet since the first few \si{\Gyr}, and because of this alignment, only a small component of the tidal force torques the Local Group, suppressing the angular momentum growth. Typical LG-like pairs in a large unconstrained simulation are instead oriented almost randomly and end with about three times as much angular momentum. The MW and M31 are on their first approach in every sample and merge about \SI{6}{\Gyr} from now. When accounting for the velocity shift due to the LMC, the orbit of the MW+LMC barycentre with M31 remains nearly radial ($|\vtan|<\SI{33}{\kms}$ at 68 per cent), but the merger time is delayed to \SI{\sim7}{\Gyr}. The reported Gaia DR4 proper motion of M31, which implies $\vtan\approx\SI{190}{\kms}$, is offset by Milky Way foreground stars at the faint end of the sample. Accounting for this foreground in a joint fit (with an improved quasar zero point) gives $(v_\alpha, v_\delta)=(-22\pm10,\,-26\pm10)$\,\si{\kms}, consistent with our \LCDM reconstructions.}


   \maketitle

\section{Introduction}
\label{sec:intro}
The Milky Way (MW) and M31 are presently \SI{\sim780}{\kpc} apart and approach each other at about \SI{110}{\kms}. The component of M31's velocity perpendicular to our line of sight, \vtan, sets the orbital angular momentum of the pair. This angular momentum was zero at early times when their Lagrangian region was moving apart with the Hubble flow, and gradually grew to its present-day value through the tidal torques of surrounding matter \citep{raychaudhuryLynden-Bell1989,sawalaTimelessTimingArgument2023a}. It influences the timing argument. The classical form of the timing argument assumes a radial first-approach MW--M31 orbit \citep{kahnIntergalacticMatterGalaxy1959}, and based on the present-day distance, infall velocity and age of the Universe, infers a mass for the MW--M31 pair, one of the first measurements of dark matter. Modern versions calibrate this estimator on cosmological simulations \citep{liMassesLocalGroup2008} and show that the inferred mass depends strongly on the adopted \vtan \citep{carlesiConstrainingMassLocal2017}. The tangential velocity also determines the fate of the Local Group (LG). With the relatively tangential proper motion of \citet{salomonProperMotionAndromeda2021} ($\vtan=\SI{82\pm31}{\kms}$), the probability that the MW and M31 merge within \SI{10}{\Gyr} is only about 50 per cent \citep{sawala2025}, while with their more radial DR4-based proper motion, \citet{wu2026dr4} find 94 per cent.

Measuring \vtan directly has proven difficult. The Hubble Space Telescope (HST) gives a velocity consistent with a radial orbit \citep{sohnM31VelocityVector2012,vandermarelM31VelocityVector2012}. Some Gaia measurements allow for larger \vtan, but have been limited by systematics: there are large (\SI{>100}{\kms}) and statistically incompatible differences between measurements using different subsamples of the data (e.g. separating by red versus blue stars, \citealt{salomonProperMotionAndromeda2021}, by separating different quadrants, \citealt{rusterucciReassessingProperMotions2024}, or different astrometric solution pipelines, \citealt{wuRevisitingProperMotions2025}). Recently, \citet[][hereafter GC26]{gaiadr4lg2026} found a DR4-derived proper motion that implies $\vtan\approx\SI{190}{\kms}$ (\numrange{16}{84} per cent range \SIrange{183}{251}{\kms}, although the authors caution against using the systemic motion at its formal precision). Taken at face value, the GC26 motion would double the timing mass of the LG, require at least \SI{\sim6e12}{\Msun} for the pair to be bound, and double the scatter of the local Hubble flow, from \numrange{34}{36} to \SIrange{63}{79}{\kms} \citep{sawala2026dr4}. An independent analysis of the DR4 data based on catalogued supergiants \citep{wu2026dr4} finds a nearly radial motion instead, and attributes the offset of the GC26 red sample to Milky Way foreground stars.

In unconstrained \LCDM simulations, Local Group-like halo pairs have a median \vtan of about \SI{80}{\kms} \citep{liMassesLocalGroup2008}. When the first direct measurement gave a much smaller value for the LG (\SI{17}{\kms}, with $\vtan\le\SI{34}{\kms}$ at $1\sigma$), \citet{vandermarelM31VelocityVector2012} suggested that the local environment of the LG might be the reason. The galaxies surrounding our Local Group recede with a remarkably cold Hubble flow \citep{aragon-calvoUnusualMilkyWaylocal2023}, with a scatter of only \SIrange{15}{30}{\kms} about a linear (but perturbed) Hubble law out to a few Mpc \citep{karachentsevVeryLocalHubble2002,karachentsevHubbleFlowLocal2009}. The galaxies lie in a planar configuration called the Local Sheet \citep{tullyOurPeculiarMotion2008}, and the closest \SI{e12}{\Msun} galaxies lie in a ring-like structure within this sheet called the ``Council of Giants'' at \SI{3.75}{\Mpc} \citep{mccallCouncilGiants2014}. This sheet is not only visible in the positions of galaxies, but from their dynamics, we know that their configuration coincides with a large-scale sheet in the overall (dark) matter distribution around us \citep{wempeMassDistributionLocal2026}.

To investigate the link between orbit and environment, our recently developed field-level inference of the LG \citep[][hereafter W24]{wempeConstrainedCosmologicalSimulations2024} is ideal. This inference resulted in a fair and representative sample of the subset of all \LCDM universes that simultaneously satisfy the constraints in our observation likelihood. One therefore gets a representative set of simulations for the (dark) matter distribution, and its history given our observations of the Local Group and its dynamics. With this, we investigate the question of the MW--M31 orbit, namely whether it was always on first infall, what is the present-day orbit (more radial or more tangential), and also what is the future of the Local Group.

This paper proceeds with our physical argument on why the MW--M31 orbit should be radial (\cref{sec:radial}). Then we quantify what \vtan is implied given our environment using our field-level inference framework in \cref{sec:posterior}. In \cref{sec:tng} we further test the physical argument by inspecting the Local Group environments and the angular momentum acquisition histories, comparing them with LG-like pairs without an environmental constraint. \Cref{sec:orbit} presents what this implies for the past and future orbit of the Local Group, and \cref{sec:discussion,sec:conclusions} discuss the results and conclude. In \cref{app:hmc} we verify that the Hamiltonian Monte Carlo sampler can freely move between orbit classes, and \cref{app:dr4} gives our re-analysis of the Gaia DR4 M31 and M33 proper motions.

\section{Why should the MW--M31 orbit be nearly radial?}
\label{sec:radial}
Just after the Big Bang the progenitors (or progenitor material) of the MW and M31 start by moving apart with the Hubble flow. The pair therefore begins without relative angular momentum, and any tangential velocity it has today was produced by gravitational torques from the surrounding mass. Tidal shear gives their material angular momentum already at first order in perturbation theory, but this grows as $a^2\dot D$ ($a^{3/2}$ in an Einstein--de Sitter universe) \citep{white1984}. Up to quadrupole order, the surroundings act on the pair only through their tidal tensor $T_{ij}=\partial_i\partial_j\phi$, and the torque on a pair at separation $\vb*r$ is
\begin{equation}
  \vb*{\tau} \propto \vb*r\times(T\,\vb*r).
  \label{eq:torque}
\end{equation}
It vanishes when $T\vb*r$ is parallel to $\vb*r$, or equivalently, when the pair aligns with a principal axis of the tide. In that case the tidal force acts purely along the pair axis, with no transverse component. When the pair lies in the plane spanned by two principal axes of $T$, with eigenvalues $\lambda_a$ and $\lambda_b$, at an angle $\phi$ from one of them,
\begin{equation}
  |\vb*{\tau}|\propto(\lambda_a-\lambda_b)\,r^2\sin2\phi .
  \label{eq:torque_plane}
\end{equation}
The torque scales with the overall tidal field, and is strongest at \ang{45} between the most stretching and most compressive axes. If the pair lies inside a plane of small $\lambda_a-\lambda_b$, or close to a principal axis, the torque is small.

Our Local Group lies in a very particular environment. \citet{wempeMassDistributionLocal2026} show that the MW and M31 are embedded in a massive sheet roughly aligned with the supergalactic plane, dynamically required to reconcile the mean velocity--distance relation of the local Hubble flow with the masses, separation and relative velocity of the MW and M31. This sheet extends beyond \SI{10}{\Mpc}, with voids above and below it (their Fig.~2). The MW--M31 axis lies in the plane of this sheet, whose normal is within \ang{12} of the pole of the observed Local Sheet. The observed MW--M31 axis is likewise inclined by only \ang{11} to the plane of the Local Sheet \citep{mccallCouncilGiants2014}. The pair has been in this plane for most of its history: the sheet is in place from \SIrange{3}{4}{\Gyr} onwards \citep{woudenberg2026}, and the MW and M31 have accreted mostly within it since $z\sim2$ \citep[][their~Fig. 6]{wempeEffectEnvironmentMass2025}.

This sheet is furthermore approximately axisymmetric about its normal (\citealt{wempeMassDistributionLocal2026}, Fig.~2). The tidal tensor has (at its centre) a compressive eigenvector normal to the plane, and every direction within the sheet is also (approximately) an eigenvector. For a pair in the plane, \cref{eq:torque_plane} applies with the two in-plane eigenvalues, but their difference, $\lambda_1-\lambda_2$, is small because the sheet is nearly axisymmetric. There is some non-axisymmetry found in the mass distribution at closer distances between 1 and \SI{2}{\Mpc}, but since this is oriented along the MW--M31 axis, $\phi\approx 0$, and the torque remains small. A tilt out of the plane would have brought in the much larger difference between the in-plane and normal eigenvalues, set by the strong compression towards the sheet. Strong torquing would need therefore to come from departures from axisymmetry or mirror symmetry about the sheet or from early times before the sheet formed and the Local Group lay in it. Additionally, our quiet and low-density surroundings, required by the only weakly perturbed and cold Hubble flow, reduce the overall magnitude of the tide. We thus expect a weak torque and a nearly radial orbit.

\section{The tangential velocity of the constrained Local Group}
\label{sec:posterior}
To verify whether the intuition from \cref{sec:radial} is correct, and whether \LCDM indeed predicts a nearly radial orbit, in this section we quantify it by considering the results of the field-level inference of the Local Group by W24 as well as several new inferences.

\subsection{Field-level inference of the Local Group}
W24 performed an inference of the initial condition field of a \SI{40}{\Mpc} box around the LG with Hamiltonian Monte Carlo in the \textsc{borg} framework \citep{jascheBayesianPhysicalReconstruction2013,jaschePhysicalBayesianModelling2019}, creating a fair sample of \LCDM realisations statistically consistent with the observed present-day properties of the Local Group. The likelihood constrains the present-day \SI{100}{\kpc}-filtered masses and positions of the MW and M31 haloes at $z=0$, their 3D relative velocity (with a \SI{10}{\kms} model error), and the line-of-sight velocities of 31 isolated galaxies at \SIrange{1}{4}{\Mpc} that trace the surrounding velocity field (with a \SI{35}{\kms} intrinsic scatter per tracer plus the distance errors). It also constrains M31's tangential velocity from the blue Gaia EDR3 sample of \citet{salomonProperMotionAndromeda2021} with its quoted errors.

\begin{figure}[tbp]
    \centering
    \includegraphics[width=\linewidth]{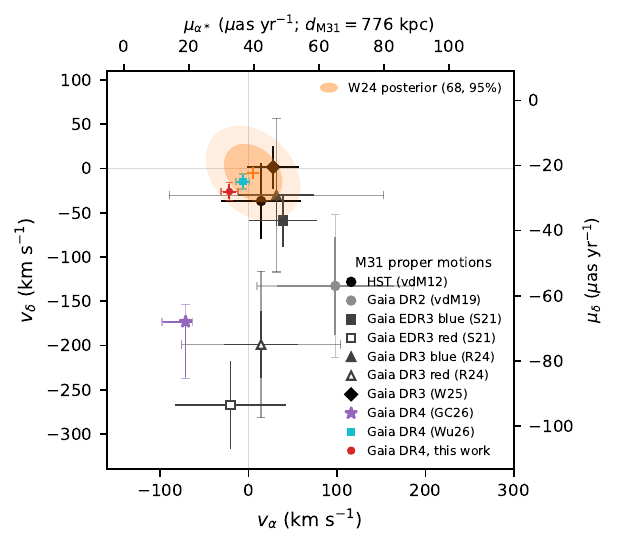}
    \caption{Sky-plane velocity of M31 relative to the MW at M31's distance, with $v_\alpha$ towards the east (increasing right ascension) and $v_\delta$ towards the north. The top and right axes show the corresponding proper motions for a distance of \SI{776}{\kpc} and the solar motion adopted in our likelihood. The points with error bars show measured proper motions converted into this frame ($1\sigma$, with dark bars for statistical errors and lighter capped bars including the quoted systematic errors converted to $1\sigma$). Filled symbols denote HST \citep[circle;][]{vandermarelM31VelocityVector2012}, Gaia DR2 \citep[grey circle;][]{vandermarel2019}, blue Gaia EDR3 \citep[square;][]{salomonProperMotionAndromeda2021}, blue Gaia DR3 \citep[triangle;][]{rusterucciReassessingProperMotions2024}, Gaia DR3 \citep[diamond;][]{wuRevisitingProperMotions2025}, Gaia DR4 from GC26 (purple star with asymmetric errors), Gaia DR4 from \citet[][cyan square]{wu2026dr4} and our re-analysis of DR4 (red circle, \cref{app:dr4}). Open symbols show the red subsamples of the two Gaia (E)DR3 studies. The shaded orange ellipses mark the 68 and 95 per cent probability regions of the W24 posterior (168 Gadget-4 resimulations, with the orange cross marking the mean).}
    \label{fig:vtsky}
\end{figure}

Here we use 169 equispaced Gadget-4 \citep{springelSimulatingCosmicStructure2021} resimulations of initial conditions taken from the chains (the same sample as in \citealt{wempeMassDistributionLocal2026}), with a particle mass of \SI{1.9e7}{\Msun} and a softening of \SI{1.5}{\kpc}$/h$ in the high-resolution region. We exclude one run in which our automated subhalo matching assigned both the MW and M31 to the same subhalo at $z=0$, leaving 168 resimulations. Since the HMC chains have autocorrelations, we characterise the statistical power by the effective sample size (ESS) of the 3D initial-condition field, which is the slowest-mixing quantity we measure. Across the full W24 chain the ESS is 31 (and 25 across the 168 resimulations), so the Monte Carlo uncertainty on a posterior mean is about a fifth of the posterior scatter (\SI{\approx4}{\kms} per velocity component). In the Gadget-4 resimulations, the MW and M31 velocities are taken as the mean velocities of their bound \textsc{subfind-hbt} subhaloes \citep{springelSimulatingCosmicStructure2021}, whereas the likelihood constrains the \SI{100}{\kpc}-filtered velocities of the haloes. This results in the subhalo velocities adding \SIrange{15}{27}{\kms} of scatter per draw relative to the filtered velocities, without shifting the mean. To compare all inferences on the same footing, \cref{tab:posteriors} and \cref{fig:likterms} use the chain draws directly, while \cref{fig:vtsky} shows the Gadget-4 resimulations.

In \Cref{fig:vtsky}, the inferred M31--MW tangential velocity is compared with  measurements of the M31 proper motion. The tangential velocity posterior is centred on an approximately radial orbit, with $|\vtan|<\SI{30}{\kms}$ at 68 per cent and \SI{<50}{\kms} at 95 per cent in the W24 chains (\SI{<63}{\kms} at 95 per cent in the Gadget-4 resimulations). Interestingly, and already noted by W24, it lies about $1.5\sigma$ from the blue Gaia EDR3 value in its likelihood \citep{salomonProperMotionAndromeda2021}, showing some tension between this proper motion measurement and some other part of the posterior. Another term in the posterior must have pushed it there, which we will argue is the constraint on the flow surrounding the Local Group.

The recent Gaia DR4 motion of GC26, which implies $|\vtan|\approx\SI{190}{\kms}$, is in strong tension with this posterior. We compare it with our own re-analysis of the DR4 data (\cref{app:dr4}) in \cref{sec:pmcomp}.

\subsection{Which constraints make the orbit radial?}
\label{sec:updated}
\begin{figure}[tbp]
    \centering
    \includegraphics[width=\linewidth]{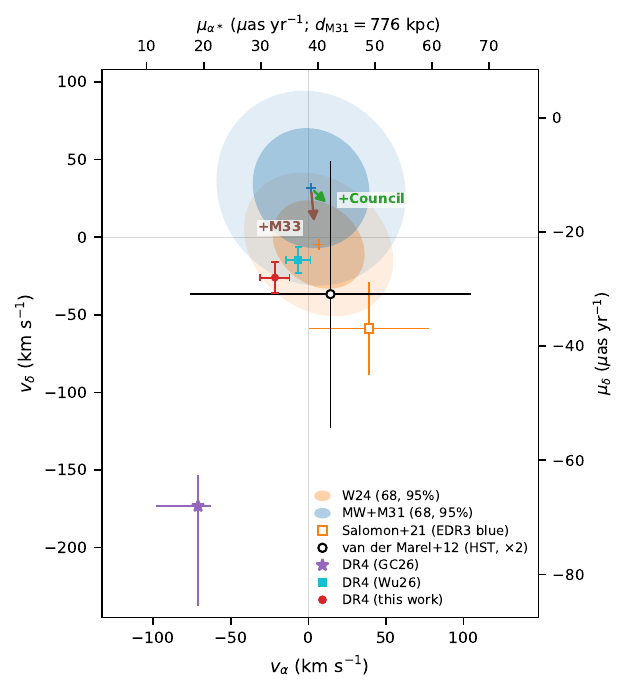}
    \caption{Constrained posteriors compared with the proper-motion terms in their likelihoods, in the M31 sky-plane velocity frame of \cref{fig:vtsky} (with the corresponding proper motions on the top and right axes). The shaded orange and blue ellipses show the 68 and 95 per cent probability regions of the W24 and updated MW+M31 chain draws, with crosses marking the Monte Carlo error on each posterior mean. To keep the panel legible, the green and brown arrows from the MW+M31 mean show the shifts in posterior mean when adding the Council of Giants or M33 constraints (full widths are listed in \cref{tab:posteriors}). The open orange square is the blue Gaia EDR3 measurement used in the W24 likelihood, and the black circle indicates the likelihood for the updated chains, namely the HST proper motion with doubled errors. The purple star, cyan square and red circle show the Gaia DR4 systemic motions of GC26, \citet{wu2026dr4} and our re-analysis (\cref{app:dr4}), with all errors combined.}
    \label{fig:likterms}
\end{figure}

We perform four new inferences to test what makes \vtan so small in W24. All of them, to be described in detail in a forthcoming paper (Wempe et al., in prep.), use a box twice as large (\SI{80}{\Mpc}) and a finer mesh, giving more accurate forces, and use the No U-Turn Sampler (NUTS, \citealt{hoffmanNoUTurnSamplerAdaptively2011}). Each variant uses four chains, and all reproduce the observed separation and radial velocity; we also test accounting for the velocity offset induced by the Large Magellanic Cloud (LMC) in \cref{sec:reflex}. \Cref{tab:posteriors} summarises all posteriors, and \cref{fig:likterms} compares them with the proper-motion terms in their likelihoods.

In the first test (the MW+M31 chains), we repeat the W24 likelihood but make the proper-motion term nearly uninformative to isolate the environmental effect, taking the HST proper motion \citep{vandermarelM31VelocityVector2012} with doubled errors (about \SI{90}{\kms} per component) and increasing the model error on the Galactocentric-to-halo offset from 10 to \SI{15}{\kms} per component. This increases $v_\delta$, giving $|\vtan|<\SI{51}{\kms}$ (68 per cent). Because the proper-motion error is nearly four times wider than the posterior, this small tangential velocity comes from the prior, the halo constraints and the Hubble flow rather than from the direct likelihood on the proper motion. The larger $v_\delta$ than the W24 chains can be attributed solely to the change in the proper-motion likelihood: importance-reweighting the MW+M31 draws to the W24 constraint recovers the W24 posterior to within $12\pm8$\,\si{\kms}, which is not statistically significant.  The other differences, the larger box and a more accurate forward model therefore have only a minor effect. Gadget-4 reruns of 220 MW+M31 draws give the same $|\vtan|$ distribution as the chains.

In the second test, we add constraints on eight Council of Giants galaxies \citep{mccallCouncilGiants2014}. We enlarge the high-resolution region from 10 to \SI{15}{\Mpc} to cover the new haloes. The posterior mean changes little (green arrow in \cref{fig:likterms}). The scatter decreases from 26 to \SI{18}{\kms} in $v_\delta$ (which lies approximately inside the sheet), but increases from 25 to \SI{37}{\kms} in $v_\alpha$. With an effective sample size of only 17, these changes in scatter are not conclusive, however.

We also try adding M33 as a constraint, matching its \SI{50}{\kpc}-filtered mass, position and velocity, assuming the water-maser proper motion of \citet{brunthaler2005} with doubled errors. This moves the posterior mean slightly toward a more radial orbit, but given the disagreement with the DR4 motion (\cref{sec:pmcomp}), it is hard to draw firm conclusions from this (see also \cref{sec:reflex}).

\begin{table*}
    \caption{M31 velocity relative to the MW in the constrained posteriors, and its distance from our re-analysed Gaia DR4 measurement.}
    \label{tab:posteriors}
    \centering
    \small\setlength{\tabcolsep}{5pt}\renewcommand{\arraystretch}{1.25}
    \begin{tabular}{l
                    S[table-format=-2.0(2)]
                    S[table-format=-2.0(2)]
                    S[table-format=2.0]
                    S[table-format=3.0]
                    S[table-format=-3.0]
                    S[table-format=2.0]
                    S[table-format=1.1, table-space-text-post={$\sigma$}]}
    \toprule
    posterior & {$v_\alpha$} & {$v_\delta$} & \multicolumn{2}{c}{$|\vtan|$ upper limit} & {\vrad} & {ESS}
      & {tension with} \\
    \cmidrule(l{2pt}r{2pt}){4-5}
    & {(\si{\kms})} & {(\si{\kms})} & {68\,\%} & {95\,\%} & {(\si{\kms})} & & {DR4 (this work)} \\
    \midrule
    W24                      & 7 \pm 20 & -5 \pm 19 & 30 & 50 & -100 & 31 & 1.3{$\sigma$} \\
    MW+M31                   & 2 \pm 25 & 32 \pm 26 & 51 & 86 & -96 & 66 & 1.8{$\sigma$} \\
    MW+M31+Council           & 12 \pm 37 & 21 \pm 18 & 48 & 97 & -96 & 17 & 1.8{$\sigma$} \\
    MW+M31+M33               & 4 \pm 31 & 9 \pm 29 & 49 & 69 & -105 & 18 & 1.0{$\sigma$} \\
    MW+M31, no flow tracers  & 14 \pm 49 & -15 \pm 50 & 80 & 124 & -113 & 42 & 0.4{$\sigma$} \\
    \midrule
    MW+M31 + LMC offset$^a$  & 16 \pm 26 & 15 \pm 23 & 33 & 53 & -104 & 41 & 1.9{$\sigma$} \\
    \bottomrule
    \end{tabular}
    \tablefoot{All rows are computed from the chain draws. Columns $v_\alpha$ and $v_\delta$ give the posterior mean and standard deviation in the sky plane, while $|\vtan|$ is reported as 68th and 95th percentile upper limits because $|\vtan|\geq0$ (a radial posterior with scatter $\sigma$ per component has a median $|\vtan|$ of $1.2\sigma$). The median radial velocity \vrad includes the Hubble flow, and ESS is the effective sample size of the 3D initial-condition field. The last column gives the two-dimensional Gaussian-equivalent distance from the Gaia DR4 motion of this work (\cref{app:dr4}). $^a$Discussed in \cref{sec:reflex}. $v_\alpha$, $v_\delta$, \vrad and the DR4 tension are in the same Galactocentric reference frame as before, but the $|\vtan|$ upper limits describe the orbit of M31 with the MW+LMC barycentre.}
\end{table*}

\label{sec:noflow}As a last experiment, we remove the flow tracers from otherwise identical chains. This leaves the posterior consistent with a radial orbit, but doubles its width to $|\vtan|<\SI{80}{\kms}$ (68 per cent) and makes the infall faster, with $\vrad=\SI{-113}{\kms}$ compared with \SI{-96}{\kms} (\cref{tab:posteriors}). We verify that these no-flow chains are statistically unbiased by comparing them against MillenniumTNG-Dark (\cref{sec:tng}). Weighting each LG-like pair in MillenniumTNG-Dark by the same halo and proper-motion likelihood yields the same median $|\vtan|$ (62 versus \SI{63}{\kms}) and radial velocity (\SI{-112}{\kms}). Adding the flow likelihood to those weights lowers the median $|\vtan|$ to \SIrange{14}{20}{\kms}, although with only about five effective pairs. In both the chains and the unconstrained volume, the halo constraints and weak proper-motion term give a moderate \vtan, and the flow tracers tighten it further while slowing the infall.

\section{Tangential velocity and environment in \LCDM}
\label{sec:tng}
We have shown in \cref{sec:posterior} that the flow constraints imply a nearly radial MW--M31 orbit. In this section, we verify this result using a large dark-matter-only simulation, and explore further the mechanisms behind this.
\subsection{Local Group analogues in MillenniumTNG-Dark}
\label{sec:mtng}
We select LG-like pairs of haloes from the two fixed-and-paired dark-matter runs of MillenniumTNG740 \citep[MTNG740-DM A and B,][]{hernandezaguayo2023,pakmor2023}, run with Gadget-4 in a $500\,h^{-1}$\,\si{\Mpc} box with $4320^3$ particles of \SI{1.96e8}{\Msun} each in the Planck 2015 cosmology. We impose the ``Intermediate'' criteria of \citet{sawalaSIBELIUSProjectPluribus2022}, omitting their cuts on \vtan, sky orientation and isolation within \SI{2}{\Mpc} because the environment is what we want to study. Specifically, the individual subhalo masses lie between \num{5e11} and \SI{5e12}{\Msun}, with a combined mass of \SIrange{1.5e12}{5e12}{\Msun} and a mass ratio between 0.25 and 0.81 (the 95 per cent range of the W24 posterior). The pairs are \SIrange{0.6}{1.0}{\Mpc} apart and approach at \SIrange{50}{150}{\kms} (including the Hubble flow). Both members are central subhaloes (or one is a satellite in the group of the other), no subhalo within \SI{1}{\Mpc} of their barycentre is more massive than the smaller member, and no halo belongs to more than one pair. This yields 18\,297 pairs (9219 in A, 9078 in B), with a median \vtan of \SI{78}{\kms}.

For each LG-like pair we measure, from the particles at \SIrange{1}{4}{\Mpc}, the surrounding mass, the tidal tensor $T$ and its torque on the pair axis $|\hat r\times T\hat r|$ (\cref{eq:torque}). We also evaluate the W24 flow likelihood, the $\chi^2$ of the 31 tracer velocities, by placing the pair axis along the observed MW--M31 direction. Because the roll angle about that axis is unconstrained, we evaluate the likelihood at 48 orientations (24 roll angles and two parities). Since \LCDM is statistically isotropic and parity-invariant, each of these $48\times18\,297$ oriented pairs is an equally probable realisation of an LG seen from the observed direction, with its own $\chi^2$. We measure the same quantities in the 168 Gadget-4 resimulations of the W24 posterior.

\subsection{What causes a small tangential velocity?}
\label{sec:mtngvt}
\begin{figure*}
    \centering
    \includegraphics[width=\linewidth]{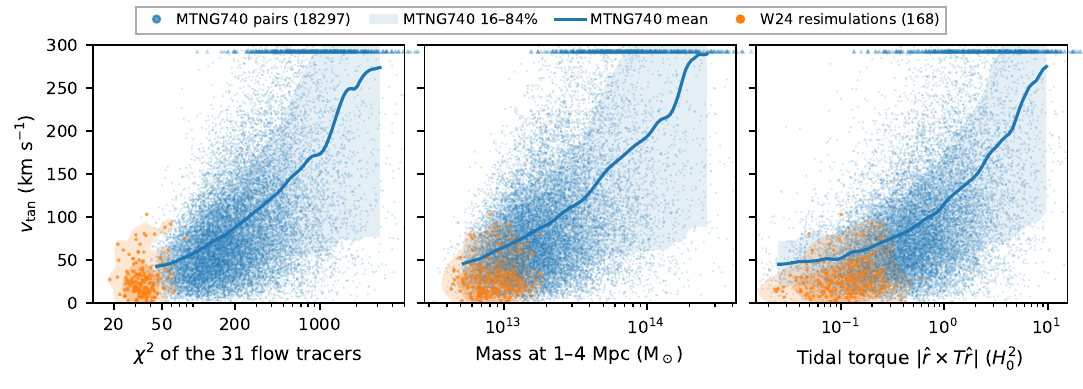}
    \caption{MW--M31 tangential velocity against the environment of \num{18297} LG-like pairs in a large dark-matter-only simulation (MTNG740-DM A+B, blue dots) and of the 168 Gadget-4 resimulations of the W24 posterior (orange dots, with shaded 68 and 95 per cent density regions). The blue curve shows the MTNG740 mean of \vtan as a function of each proxy (Gaussian-kernel regression with a bandwidth widened at the edges to span the full range), and the blue shading gives the \numrange{16}{84} per cent range. Left: $\chi^2$ of the 31 W24 flow tracers, evaluated for each MTNG740 pair at a random orientation and for the resimulations at their true orientation. Middle: mass at $1<r<4$\,Mpc. Right: tidal torque $|\hat r\times T\hat r|$ on the pair axis from particles at $1<r<4$\,Mpc, in units of $H_0^2$. The triangles at the top of each panel represent the 613 pairs with $\vtan>\SI{300}{\kms}$.}
    \label{fig:vtenv}
\end{figure*}

With this sample of LG-like halo pairs, we explore what makes a pair have a more radial orbit in \cref{fig:vtenv}. The left panel shows that a better fit to the velocity field surrounding the Local Group corresponds to a smaller \vtan (a lower flow-tracer $\chi^2$ correlates with a lower \vtan). When considering the set of pairs with a low $\chi^2$ (we take the 540 best-fitting oriented pairs, from 180 unique halo pairs, which ensures that the median $\chi^2$ matches the reconstructions), we find a median \vtan of \SI{29}{\kms} (against \SI{78}{\kms} for all pairs). When accounting for an LMC-induced velocity offset (\cref{sec:reflex}), the median \vtan is unchanged (\SI{\approx30}{\kms}).

One possible mechanism for this link between matching the surrounding flow and \vtan is the velocity dipole of the tracers. Because tracer velocities are measured relative to the MW, any net radial expansion around the MW--M31 barycentre means that a large tangential MW--M31 velocity would show up as a sky dipole on the tracer velocities, which the inference could exploit. This argument was used by \citet{penarrubiaTimingConstraintTotal2016} to estimate the LMC-induced velocity offset, while assuming radial MW--M31 motion. To test how much of our constraint comes from this dipole, we marginalised over a free dipole vector in the flow selection. That raises the median \vtan only slightly, to \SIrange{30}{32}{\kms}.

Instead, we consider how the environment of the constrained LGs differs from LG-like pairs without an environment constraint, in the middle and right panels of \cref{fig:vtenv}. The constrained LGs lie at the low end of the mass at \SIrange{1}{4}{\Mpc} and, as a result, also at the low end of the present-day tidal torque. The observed flow selects pairs with a low surrounding mass at \SIrange{1}{4}{\Mpc}, so the present-day tidal force on the pair, $|T\hat r|$, and similarly the tidal torque, is about half that on typical LG-like pairs.

\subsection{The orientation of the pair}
\label{sec:orient}
The torque also depends on how the pair is oriented in the tide (\cref{sec:radial}). We expand $|\hat r\times T\hat r|=|T\hat r|\sin\psi$,  so that $\sin\psi$ is the fraction of the tidal force that exerts torque on the pair. At present day, the median for the constrained LGs is 0.31, versus 0.72 for typical pairs, showing a strong reduction of torquing due to how the LG is oriented with respect to its environment.

To see whether this orientation is recent, we follow the material within \SI{1}{\Mpc} of the pair at $z=0$ back in time. This needs particle histories, which MTNG740-DM stores at full resolution only at $z=0$. We therefore use MTNG-L500-2160-DM, which has the same initial phases at 8 times lower mass resolution and full snapshots at ten epochs from $z=7$, and match the pairs to their counterparts there (99 per cent are recovered). We trace the 168 W24 resimulations, a random control of 2962 LG-like pairs, and, to test whether the history of the constrained LG is generic, the oriented pairs that fit the flow as well as the resimulations and have the same distribution of traced mass.\footnote{We match the traced-mass distribution so that the angular-momentum comparison in \cref{fig:angmom} is made at the same mass. Within bins of traced mass, we keep the oriented pairs with the lowest $\chi^2$, in numbers proportional to those of the resimulations, until their median $\chi^2$ equals that of the resimulations. This reduces the flow-selected sample to 174 oriented pairs from 62 unique pairs, with the same median \vtan of \SI{29}{\kms}.} We evaluate $T$ at the centre of mass of the traced material, from all mass outside the sphere around it that contains 95 per cent of that material.\footnote{We sum all particles within \SI{8}{\Mpc} (comoving) directly and add the tidal field of those at \SIrange{8}{16}{\Mpc}. We checked that changing the boundary to spheres containing 90 or 99 per cent of the traced material, or leaving out the distant particles, changes $\sin\psi$ by less than 0.1.}

\begin{figure}[tpb]
    \centering
    \includegraphics[width=\linewidth]{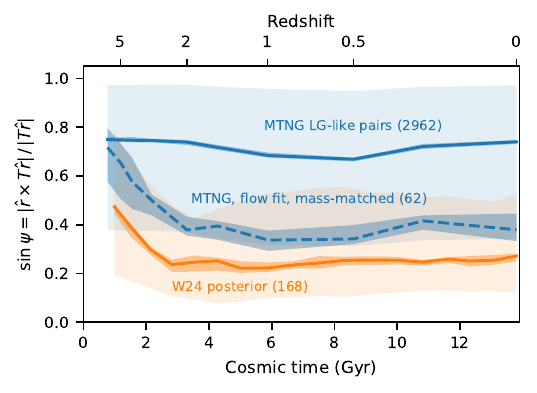}
    \caption{Fraction of the tidal force on the MW--M31 pair that exerts a torque, $\sin\psi=|\hat r\times T\hat r|/|T\hat r|$, as a function of cosmic time. Here $T$ is the tidal tensor at the centre of mass of the material within \SI{1}{\Mpc} of the pair at $z=0$, sourced by all mass outside the sphere containing 95 per cent of that material. A value of 0 means the pair lies along a principal axis of the tide and feels no torque. The solid blue curve shows 2962 random LG-like pairs in MTNG-L500-2160-DM, the dashed blue curve shows pairs that fit the local Hubble flow as well as the resimulations while matching their traced mass, and the orange curve shows the 168 W24 resimulations. Curves give the medians, with dark shading for their bootstrap error and light shading for the \numrange{16}{84} per cent range across systems. For a randomly oriented pair, $\sin\psi$ averages \numrange{0.71}{0.79} depending on the shape of the tidal tensor, and the random LG-like pairs lie in this range.}
    \label{fig:sinpsi}
\end{figure}

\Cref{fig:sinpsi} shows the evolution of this torquing fraction ($\sin\psi$) as a function of time. One can see that across all cosmic history, but especially after \SI{3}{\Gyr} (by which the sheet was mostly in place), $\sin\psi$ is much lower for the constrained LGs, showing that the specific alignment of the Local Group with its environment suppresses the growth of angular momentum compared to average LG-like pairs. This agrees with the MTNG LG-like pairs that fit the flow, whereas typical pairs stay close to a random orientation. The results also confirm the picture of \cref{sec:radial}: throughout the first \SI{\sim8}{\Gyr}, when most of the angular momentum is set, the exterior tide of both the constrained LGs and the flow-matched pairs is oblate (nearly axisymmetric about the sheet normal), so lying in the sheet plane keeps the torque low; the non-axisymmetry that develops at late times lies mostly along the MW--M31 axis and therefore adds little torque.

\subsection{The resulting angular momentum}
\label{sec:when}
\begin{figure}[tpb]
    \centering
    \includegraphics[width=\linewidth]{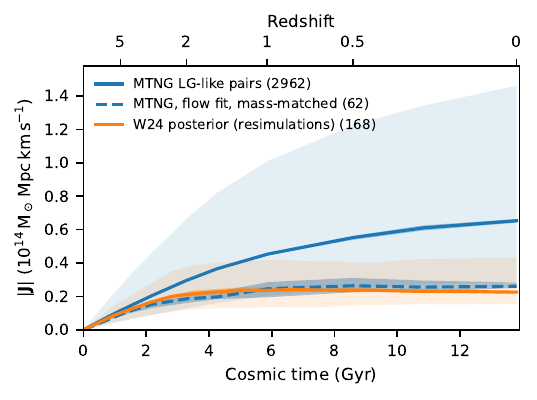}
    \caption{Angular momentum of the material within \SI{1}{\Mpc} of the pair at $z=0$, traced back in time, about the centre of mass of the traced particles. Lines and shading as in \cref{fig:sinpsi}.}
    \label{fig:angmom}
\end{figure}

\Cref{fig:angmom} shows the angular momentum buildup of the material within \SI{1}{\Mpc} of our Local Group, about its centre of mass. During the first few \si{\Gyr}, while this material is still extended and the environment is not yet sheet-like, it gains angular momentum at a similar rate in all samples. Afterwards, the constrained LGs gain little angular momentum, while typical pairs keep gaining it until today and end with about three times more. The results of the field-level inference agree well with the mass- and flow-matched sample extracted from MTNG. The quiet Hubble flow around our Local Group thus implies both relatively little surrounding mass and a favourable alignment, which both suppress angular momentum buildup from \SIrange{3}{4}{\Gyr} onwards, keeping the orbit mostly radial.

\section{The past and future orbit}
\label{sec:orbit}
\begin{figure}[tpb]
    \centering
    \includegraphics[width=\linewidth]{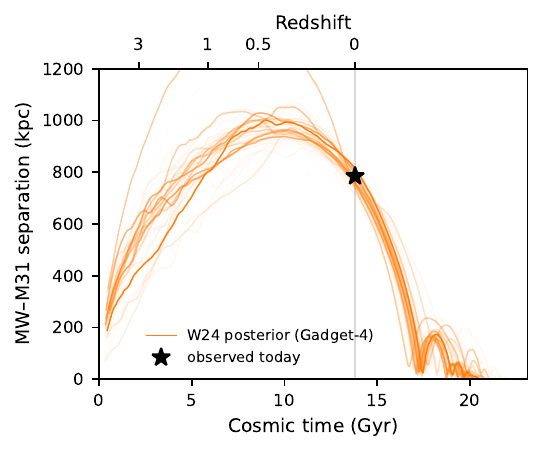}
    \caption{Physical distance against cosmic time for the past and future orbits of the MW--M31 pair in Gadget-4 resimulations of W24 posterior draws. The opacity of each of the 57 continued runs is proportional to its importance weight on the present-day separation and radial velocity (see text). The star marks the observed separation today. A video gallery of these simulations is available at \url{https://ewoudwempe.com/videos_future_mwm31/}.}
    \label{fig:orbits}
\end{figure}

In this section, we investigate the implications of the nearly radial orbit for the history and fate of the pair. \Cref{fig:orbits} shows the MW--M31 orbit in the 57 Gadget-4 resimulations of the W24 posterior (\cref{sec:posterior}, selected by present-day likelihood and holding 98 per cent of the importance weight) that were continued in their \SI{40}{\Mpc} boxes to \SI{9.3}{\Gyr} past today. Because the orbital phase of the MW--M31 pair differs slightly between Gadget-4 and the approximate forward model used in the inference \citep{wempeConstrainedCosmologicalSimulations2024}, we weight each run by the ratio of its present-day MW--M31 separation and radial-velocity likelihoods in the two models. This importance sampling yields a posterior sample of the orbit with an effective sample size of 15.

All samples are on their first approach, that is, none have a past pericentre (defined as a local minimum in separation below \SI{400}{\ckpc}), and the closest approach before today is at least \SI{730}{\ckpc}. The first future pericentre occurs $3.5\pm0.3$\,\si{\Gyr} from today, and the pair merges (meaning the separation of the two main haloes remains below \SI{30}{\kpc}) $6.0\pm0.5$\,\si{\Gyr} from today. The updated \SI{80}{\Mpc} MW+M31 chains agree, with all 16 continued Gadget-4 reruns on first approach, reaching first pericentre after $3.4\pm0.3$\,\si{\Gyr} and merging after $6.4\pm0.4$\,\si{\Gyr} when importance-weighted (one run with negligible weight merges only after \SI{9.7}{\Gyr}). These times are close to those found by \citet{vandermarel2012iii} for the HST proper motion.

We furthermore checked in \cref{app:hmc} that the absence of past pericentres is not an artefact of the HMC sampling. Chains initialised from LG-like pairs from TNG300-Dark that experienced a previous pericentre will in a few draws match the LG constraints (with the same median log-likelihood of $-20$ as the production chains), while keeping that pericentre, but all subsequently migrate onto first-approach orbits (\cref{app:hmc}). The preference for a first approach is therefore driven by prior volume instead of by likelihood fit. With zero past pericentres observed across the W24 chains (ESS 31) and 181 orbits of the updated MW+M31 chains, the posterior probability of a past pericentre is below 9 per cent at 95 per cent confidence. In TNG300-Dark itself, none of the 440 unconstrained pairs matching the observed separation and radial velocity have had a pericentre below \SI{400}{\ckpc}, limiting that fraction to below 0.7 per cent.

\citet{hartlStrigari2025} report a past pericentre in 13 per cent of LG-like pairs in TNG300, but they count shallow dips at any separation and do not cut on the amplitude of the radial velocity. Applying similar cuts and counting any physical dip of at least \SI{50}{\kpc}, we also find 13 per cent in TNG300-Dark, but this drops to 1.4 per cent for a local minimum within \SI{400}{\kpc} (physical), and to 0.2 per cent (1 of 440 pairs) with stricter separation, mass and velocity cuts, even before taking into account the LG environment.

\section{Discussion}
\label{sec:discussion}
\subsection{Why the Local Group environment implies a radial orbit}
The constrained LGs and the flow-matched pairs have little angular momentum for two reasons: their axis has lain in the plane of a nearly axisymmetric sheet since $z\sim2$ (\cref{fig:sinpsi}), and there is relatively little mass around them (\cref{fig:vtenv}). The second matters only at late times, because the tidal pull on the constrained LGs was as strong as on typical pairs for the first \SI{\sim6}{\Gyr}. The alignment matches the tendency of LG-like pairs to lie along the slowest-collapse axis of the cosmic web \citep{foreroRomeroGonzalez2015}, which in our reconstructions lies within the plane of the Local Sheet.

\subsection{Comparison with the measured proper motions}
\label{sec:pmcomp}
With its quoted errors, the GC26 systemic motion lies $7\sigma$ from the constrained posteriors, or \numrange{3.9}{4.7}$\sigma$ when symmetrising its asymmetric errors. \citet{sawala2026dr4} likewise showed that this motion would make the local Hubble flow far hotter than observed, consistent with our finding that the flow tracers disfavour a large \vtan. Our re-analysis (\cref{app:dr4}) traces the GC26 offset to Milky Way foreground stars entering the sample at faint magnitudes, confirming what \citet{wu2026dr4} found for the GC26 red sample. Modelling the foreground explicitly with a less noisy quasar zero point gives $(\mu_{\alpha*},\mu_\delta)=(32.5\pm2.6,\,-28.0\pm2.7)$\,\si{\uasyr}, or $(v_\alpha,v_\delta)=(-22\pm10,\,-26\pm10)$\,\si{\kms}, which is $3\sigma$ from a radial orbit and lies \numrange{1.0}{1.9}$\sigma$ from the constrained posteriors (\cref{tab:posteriors}), with four times the precision of HST and twice that of Gaia DR3. The independent supergiant measurement of \citet{wu2026dr4} likewise sits within $1.3\sigma$ of the posteriors. It agrees with ours in $\mu_\delta$ and differs by \SI{4.1}{\uasyr} ($1.2\sigma$) in $\mu_{\alpha*}$, an offset largely due to restricting our sample to the colour range calibrated by quasars. Without that cut our measurement lies within $1\sigma$ of theirs (\cref{app:dr4}).

The precise proper-motion measurements thus agree with each other and with the \LCDM prediction, disfavouring the larger \vtan of earlier estimates. Satellite-based estimates \citep{vandermarelLGmass2008,salomonTransverseVelocityAndromeda2016} assume that the line-of-sight velocities of M31's satellites and neighbouring LG dwarfs trace M31's transverse motion without net rotation or streaming. However, roughly half of M31's satellites belong to a thin, co-rotating plane \citep{ibataVastThinPlane2013}, whose rotation projects directly onto the velocity gradients used by those methods. In Gaia (E)DR3, the offset of the red samples \citep{salomonProperMotionAndromeda2021,rusterucciReassessingProperMotions2024} has been linked mainly to differences between five- and six-parameter astrometric solutions \citep{wuRevisitingProperMotions2025}, while Milky Way foreground stars, which contaminate red selections far more heavily than blue ones (\cref{app:dr4}), likely also contribute.

For M33, the tension between measurements remains unresolved. Our DR4 motion differs from the water-maser value \citep{brunthaler2005} by \SI{127}{\kms} in $v_\alpha$ ($4.1\sigma$), smaller than the GC26 offset (\SI{\approx180}{\kms}, $5.5\sigma$) but still highly significant, and \citet{wu2026dr4} find a comparable $4.8\sigma$ discrepancy. Less precise Gaia DR2 and DR3 measurements agree with ours within $1.6\sigma$. The maser velocity is derived from a single star-forming region, IC\,133, corrected for internal rotation by $(-18.5,-21.6)$\,\si{\uasyr} using a tilted-ring H\,{\sc i} model \citep{corbelliWarpedDiskModel1997}, so the \SI{32}{\uasyr} difference in $\mu_{\alpha*}$ exceeds the entire rotation correction. A reanalysis of the very long baseline interferometry (VLBI) data that includes additional epochs, a more thorough understanding of the systematics of Gaia DR4 and how they affect the proper motion of M33, or the longer Gaia DR5 baseline, might help resolve this discrepancy.

\subsection{The effect of satellites and the LMC velocity offset}
\label{sec:reflex}
The inferences (\cref{sec:posterior}) and MillenniumTNG-Dark analysis (\cref{sec:tng}) constrain the velocities of the MW and M31 haloes, defined in the chains as the \SI{100}{\kpc} Gaussian-filtered velocity
\begin{equation}
  \vb*v_{\rm filt} = \frac{\int \rho(\vb*x)\,\vb*v(\vb*x)\,\exp\!\left(-\|\vb*x\|^2 / 2\sigma^2\right)\dd{\vb*x}}{\int \rho(\vb*x)\,\exp\!\left(-\|\vb*x\|^2 / 2\sigma^2\right)\dd{\vb*x}}, \quad \sigma = \SI{100}{\kpc},
  \label{eq:vfilt}
\end{equation}
and in MTNG as the mean velocity of the particles bound to each subhalo. However, observed proper motions and line-of-sight velocities measure the relative motion of the inner galaxies (Sgr A* in the Milky Way and the stellar disc of M31). These differ from the \SI{100}{\kpc}-filtered halo velocities by the motion of each inner galaxy relative to its outer halo, which in the Milky Way is driven primarily by the recent infall of the LMC.

Because our simulations do not place an LMC at its observed position and velocity, the simulated \SI{100}{\kpc} halo represents the combined MW+LMC system rather than the perturbed inner MW. The LMC offsets the inner MW from \cref{eq:vfilt} in two ways: through the reflex motion of the inner MW relative to its outer halo, and through the momentum of the LMC itself (both bound and recently stripped) inside the \SI{100}{\kpc} filter. In the first-infall N-body models of \citet{vasilievEffectLMCMilky2023}, the halo-only reflex offset inside \cref{eq:vfilt} is \SIrange{9}{20}{\kms} for $M_{\rm LMC}=\SIrange[range-exponents = combine]{0.5e11}{1.5e11}{\Msun}$, consistent with the \SIrange{\approx16}{19}{\kms} inferred from all-sky halo-star reflex measurements \citep{petersenDetectionMilkyWay2021,bystromExploringInteractionMW2024,chandraAllskyKinematicsDistant2025,brooks2026,li2026desi}. Including the LMC's own momentum in the same models increases the total offset $\boldsymbol{\Delta}_{\rm LMC}=\vb*v_{\rm GC}-\vb*v_{\rm filt}$ to \SI{24}{\kms} at $M_{\rm LMC}=\SI{0.5e11}{\Msun}$ and \SIrange{52}{54}{\kms} towards $(l,b)\approx(\ang{69},\ang{-53})$ at \SI{1.5e11}{\Msun} (nearly identical for spherical and triaxial MW haloes, with about 40 per cent of the LMC momentum carried by stripped debris). Projected onto M31, this shifts the observed velocity between the Galactic centre and the \SI{100}{\kpc}-filtered MW+LMC halo by $(\Delta v_{\rm los},\Delta v_\alpha,\Delta v_\delta)\approx(+24,-17,-24)$\,\si{\kms} at $M_{\rm LMC}=\SI{1.0e11}{\Msun}$.

To account for this offset self-consistently, we ran four new chains (ESS 41, labelled ``MW+M31 + LMC offset'' in \cref{tab:posteriors}) in which $\boldsymbol{\Delta}_{\rm LMC}$ is included in the velocity likelihood (following Appendix D of \citealt{wempeConstrainedCosmologicalSimulations2024}), with mean and $3\times3$ covariance obtained by linearly marginalising over $M_{\rm LMC}=\SI{1.0(5)e11}{\Msun}$ in the \citet{vasilievEffectLMCMilky2023} models. Because M31's own core--halo offset (e.g. from its recent major merger, \citealt{dsouzaAndromedaGalaxysMost2018,hammer23BillionYear2018}) is unmeasured, we also add $\sigma_{\rm M31}=\SI{15}{\kms}$ per component in quadrature to the M31 velocity error, matching the \SI{15}{\kms} core--halo scatter measured around M31 analogues in our resimulations.

\begin{figure}[tbp]
    \centering
    \includegraphics[width=\linewidth]{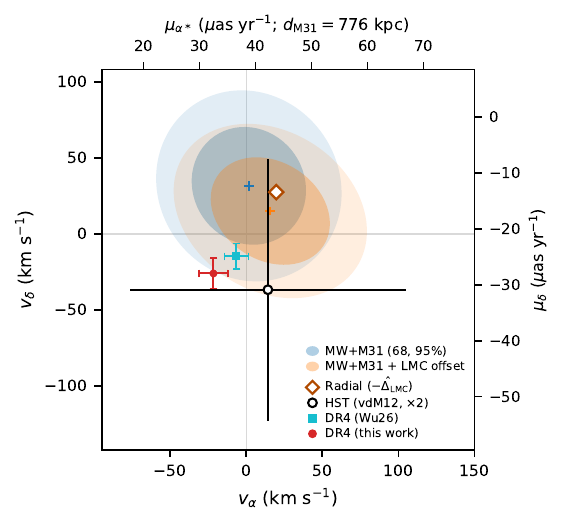}
    \caption{Predicted sky-plane velocity of M31 relative to the MW in the frame of \cref{fig:likterms}. The shaded blue and orange ellipses show the 68 and 95 per cent probability regions of the baseline MW+M31 chains and the MW+M31 + LMC offset chains in the Galactocentric frame (including the LMC offset and $\sigma_{\rm M31}=\SI{15}{\kms}$), with crosses showing the Monte Carlo error on each mean. The open diamond ($-\hat{\boldsymbol{\Delta}}_{\rm LMC}$) marks where a purely radial MW+LMC--M31 halo orbit appears in this frame. The HST likelihood term and Gaia DR4 points are as in \cref{fig:likterms}.}
    \label{fig:lmcskyvel}
\end{figure}

\begin{figure}[tbp]
    \centering
    \includegraphics[width=\linewidth]{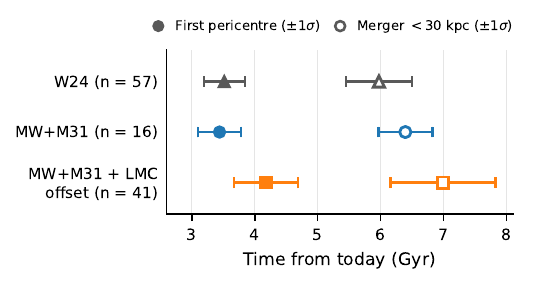}
    \caption{Future first-pericentre times (filled symbols) and merger times (open symbols, separation staying below \SI{30}{\kpc}) with $\pm1\sigma$ spreads in Gadget-4 reruns of W24 ($n=57$, grey triangles), MW+M31 ($n=16$, blue circles) and MW+M31 + LMC offset ($n=41$, orange squares), importance-weighted to the present-day MW--M31 distance and velocity. All runs merge (see text).}
    \label{fig:lmcfuture}
\end{figure}

The results are shown in \cref{fig:lmcskyvel,fig:lmcfuture}. The underlying MW+LMC--M31 halo orbit becomes even more radial than in the baseline MW+M31 chains, with $|\vtan|<\SI{33}{\kms}$ at 68 per cent and $\vrad=\SI{-73}{\kms}$. The inference finds a posterior of $M_{\rm LMC}=\SI{1.19(42)e11}{\Msun}$ compared to our prior of \SI{1.0(5)e11}{\Msun}. In the observed Galactocentric frame, the predicted sky-plane velocity is $(v_\alpha,v_\delta)=(+16\pm26,\,+15\pm23)$\,\si{\kms} with $\vrad=\SI{-104}{\kms}$ (\cref{fig:lmcskyvel}). The $+v_\delta$ bias seen in \cref{fig:likterms} reduces once the LMC offset is included, and our re-analysed DR4 measurement agrees with the prediction at $1.9\sigma$ ($1.1\sigma$ for \citealt{wu2026dr4}).

We also continued 41 thinned draws of the MW+M31 + LMC offset chains in Gadget-4 to \SI{9.3}{\Gyr} past today. Every run remains on its first approach and reaches a similar near-head-on first pericentre (\SI{\sim30}{\kpc}), and all of them merge: 37 within \SI{9.3}{\Gyr}, and the other four, which we continued to \SI{14.3}{\Gyr}, between 9.3 and \SI{10.3}{\Gyr}. Because part of the observed approach (\SI{-114}{\kms} for our adopted solar motion) comes from the LMC-induced motion of the inner MW towards M31, the velocity of the MW+LMC barycentre relative to M31 is slower today and the pericentre and merger occur later (\cref{fig:lmcfuture}). Specifically, after importance weighting to the present-day distance and velocity as in \cref{sec:orbit}, the first pericentre shifts from $3.4\pm0.3$ to $4.2\pm0.5$\,\si{\Gyr} and the merger from $6.4\pm0.4$ to $7.0\pm0.8$\,\si{\Gyr}.

Finally, for M31, we checked that in our resimulations, M31 analogues with an M33-like companion show a \SI{15}{\kms} core--halo offset and differ in \vtan by only \SI{-1\pm4}{\kms}. The chains that explicitly constrain an M33 are closer to radial in \cref{fig:likterms}, but this is with the \citet{brunthaler2005} proper motions. We tried importance-reweighting those chains to the Gaia DR4 M33 proper motion, but that does not pull M31 towards our DR4 measurement. A more complete field-level inference that includes the Milky Way, M31, the LMC, and M33 will be required to fully settle the problem of the (angular) momentum balance of the Local Group, and is planned for future work.

\subsection{Consequences for the timing argument and the fate of the Local Group}
Our results support both assumptions of the classical timing argument: the tangential velocity is small, and no posterior sample has a past pericentre (\cref{sec:orbit}). A \vtan of \SI{\sim30}{\kms} changes the timing mass little, whereas the GC26 value would double it \citep{sawala2026dr4}. Conditioning on the surrounding Hubble flow therefore tightens dynamical estimates of the Local Group substantially. This was already seen in \citet{wempeConstrainedCosmologicalSimulations2024} who found $M(\SI{<1}{Mpc})=\SI{5.2(7)e12}{\Msun}$, far more precise than estimates that do not take into account the environment \citep{liMassesLocalGroup2008}. Accounting for the LMC's momentum slows the barycentric approach of M31 (\cref{sec:reflex}), which in our inference lowers $M(\SI{<1}{Mpc})$ to \SI{4.15(63)e12}{\Msun}, an effect also discussed by \citet{penarrubiaTimingConstraintTotal2016} and \citet{chamberlainImplicationsMilkyWay2023}. We furthermore note that the same sheet that keeps the orbit radial makes the surrounding mass distribution strongly non-spherical, so extensions of the timing argument to tertiary objects that assume spherical infall do not accurately describe the LG and lead to biased mass estimates \citep[see][]{wempeMassDistributionLocal2026}.

The Local Groups in all W24 runs merge by \SI{8}{\Gyr} (\cref{sec:orbit}), and even with the LMC velocity offset included, every run merges within \SI{10.3}{\Gyr} (\cref{sec:reflex}, \cref{fig:lmcfuture}). This contrasts with the \num{\approx50} per cent probability of no merger within \SI{10}{\Gyr} found by \citet{sawala2025} using the \citet{salomonProperMotionAndromeda2021} proper motions. \citet{wu2026dr4} find a merger probability of 94 per cent within \SI{10}{\Gyr} and a median merger time of $5.1^{+1.8}_{-0.6}$\,\si{\Gyr}, consistent with our baseline result ($6.0\pm0.5$\,\si{\Gyr} in W24). Our pericentre and merger times come directly from cosmological N-body simulations and do not rely on semi-analytical dynamical friction prescriptions (as used in \citealt{sawala2025} and \citealt{wu2026dr4}, but see also \citealt{hakkinen2026}).

\section{Conclusions}
\label{sec:conclusions}
Our main findings on the orbit of the Milky Way and M31 are:
\begin{itemize}
    \item When conditioning the Local Group on its surrounding quiet local Hubble flow, \LCDM predicts a nearly radial, first-approach orbit for the MW and M31. Even with a nearly uninformative proper-motion constraint, the constrained simulations give $|\vtan|<\SI{51}{\kms}$ at 68 per cent (\SI{<30}{\kms} with the blue Gaia EDR3 proper motion), whereas removing the flow tracers doubles the width to \SI{<80}{\kms}. This is confirmed by LG-like pairs in a large unconstrained simulation (MillenniumTNG-Dark), where pairs with a random environment have \SI{78}{\kms} (median), and pairs that match the observed surrounding flow have \SI{29}{\kms}.
    \item The small \vtan is due to both the orientation of the LG with respect to its environment and the relatively low surrounding density. Since the first \SIrange{3}{4}{\Gyr}, the MW--M31 axis has lain within the plane of the large-scale sheet in which the LG is embedded. The tidal field of this sheet has been nearly axisymmetric over most of cosmic history, strongly suppressing tidal torques on the pair. Moreover, the observed flow implies isolation from nearby massive haloes and less mass at \SIrange{1}{4}{\Mpc} than around typical pairs, weakening late-time torques further. In the end, the LG is left with about a third of the angular momentum of typical LG-like pairs.
    \item We find that the large tangential velocity (\SI{\approx190}{\kms}) implied by the published Gaia DR4 proper motion of M31 (GC26) is largely driven by Milky Way foreground stars at the faint end of their sample. Modelling the foreground and using a less noisy quasar zero-point recipe gives $(v_\alpha,v_\delta)=(-22\pm10,\,-26\pm10)$\,\si{\kms}, $3\sigma$ from a radial orbit and within $1.9\sigma$ of all constrained posteriors.
    \item Accounting self-consistently for the LMC-induced velocity offset between the Galactic centre and the \SI{100}{\kpc}-filtered MW+LMC halo in the velocity likelihood keeps the barycentric halo orbit nearly radial ($|\vtan|<\SI{33}{\kms}$ at 68 per cent), reduces the $+v_\delta$ bias of the baseline chains, and agrees with our DR4 proper motion at $1.9\sigma$ ($1.1\sigma$ for \citealt{wu2026dr4}).
    \item We find that the LG is on first approach in every constrained simulation, with no past pericentre below \SI{400}{\ckpc}; although second-approach \LCDM orbits can match all constraints equally well, they are strongly disfavoured by \LCDM prior volume. In our simulations without the LMC velocity offset, the MW and M31 reach first pericentre in about \SI{3.5}{\Gyr} and merge about $6.0$ (W24) to \SI{6.4}{\Gyr} (MW+M31) from today. The LMC velocity offset slows down the halo approach and delays first pericentre and merger by about $0.7$ and \SI{0.6}{\Gyr}, to about $4.2$ and \SI{7.0}{\Gyr}.
    \item The nearly radial, first-approach orbit validates the classical assumptions of the timing argument, and together with the surrounding flow constraints enables much tighter dynamical mass estimates for the Local Group than methods that ignore the environment. Accounting for the LMC's momentum remains an important systematic, lowering our inferred enclosed mass $M(<\SI{1}{\Mpc})$ from \SI{5.2(7)e12}{\Msun} (W24) to \SI{4.2(6)e12}{\Msun}.
\end{itemize}

\begin{acknowledgements}
EW thanks Amina Helmi, Simon White, Guilhem Lavaux, Jens Jasche and Giuseppina Battaglia for helpful discussions, and Akshara Viswanathan for moral support. This work used the IllustrisTNG simulations \citep{springelFirstResultsIllustrisTNG2018,nelsonIllustrisTNGSimulationsPublic2019} and the MillenniumTNG simulations \citep{hernandezaguayo2023,pakmor2023} and we thank Volker Springel for access to the MTNG data. EW and CL acknowledge funding from the European Research Council (ERC) under the European Union's Horizon 2020 research and innovation programme (grant agreement No.~852839) and from the Agence Nationale de la Recherche (ANR project ANR-24-CPJ1-0160-01). This work was granted access to the HPC resources of IDRIS (Jean Zay) and CINES (Adastra) under the allocations AD010417761 and AD010418535 made by GENCI. The Gadget-4 simulations were run on the Freya cluster of the Max Planck Computing and Data Facility, and some reruns on the nyx cluster of the Institut de Ci\`encies del Cosmos, Universitat de Barcelona. This work has made use of data from the European Space Agency (ESA) mission {\it Gaia} (\url{https://www.cosmos.esa.int/gaia}), processed by the {\it Gaia} Data Processing and Analysis Consortium (DPAC, \url{https://www.cosmos.esa.int/web/gaia/dpac/consortium}). Funding for the DPAC has been provided by national institutions, in particular the institutions participating in the {\it Gaia} Multilateral Agreement. This work made use of generative AI tools to assist in editing the manuscript, as well as for general coding and analysis support. All outputs were verified by the authors, who remain fully responsible for the content of the paper.
\end{acknowledgements}

\bibliographystyle{aa}
\bibliography{ref,ref_extra}

\begin{appendix}
\crefalias{section}{appendix}\crefalias{subsection}{appendix}
\section{Can Hamiltonian Monte Carlo move between orbit classes?}
\label{app:hmc}
We found that none of the posterior samples in the inference had a case where the MW--M31 pair had a previous pericentre (\cref{sec:orbit}). And although the HMC chains mix well in every other quantity we have considered \citep{wempeConstrainedCosmologicalSimulations2024,wempeEffectEnvironmentMass2025}, it is possible that they never visit orbits with a past pericentre if moving between the two classes would require crossing a region of very low probability. In this appendix, we therefore perform an experiment where we start chains with initial conditions in which the LG has a past pericentre, and check whether they leave it. If the probability of a past pericentre is indeed low, almost all of the posterior mass would be in the first-approach configurations so the chains should move out. If the chains do not move out that would imply some pathology with the sampling and therefore the results.

To find such good starting initial conditions, we search TNG300-1-Dark for LG-like pairs with a past pericentre. To keep enough candidates, the selection is broader than the \citet{sawalaSIBELIUSProjectPluribus2022} criteria. Both haloes have masses of \SIrange{5e11}{5e12}{\Msun}, they are \SIrange{0.5}{1.2}{\Mpc} apart and approaching, and no comparable halo lies within \SI{1.5}{\Mpc}. Of 2653 such pairs, 14 (0.5 per cent) had a past pericentre closer than \SI{400}{\ckpc}, at $z=\numrange{0.23}{0.85}$ (none pass the stricter separation and radial-velocity cuts of \cref{sec:orbit}, because after a pericentre pairs are near their next apocentre today). We extract the white noise of an \SI{80}{\Mpc} region around each pair from the TNG300 initial conditions and put it into the multi-level \textsc{music} \citep{hahnMultiscaleInitialConditions2011} set-up of our chains. We added an external quadratic potential (tapered between 14 and \SI{26}{\Mpc}) to the \textsc{cola} gravity solver \citep{tassevSolvingLargeScale2013} to model modes larger than the box. Without this long-wavelength mode, the \textsc{cola} orbits did not reproduce TNG300. With it, all 14 do, and the remaining pericentre differences (of order \SI{40}{\ckpc}) come from the lower resolution of the chain forward model (40 time steps and a coarser mesh). We run chains from two of the pairs: pair 10, the best match to the observed LG among the 14, and pair 936. Their pericentres in the chain model are 278 and \SI{302}{\kpc} at $z=0.40$. Each pair is run both with and without the Hubble-flow tracers, using the same settings as the MW+M31 chains in \cref{sec:posterior}.

\begin{figure*}
    \centering
    \includegraphics[width=\linewidth]{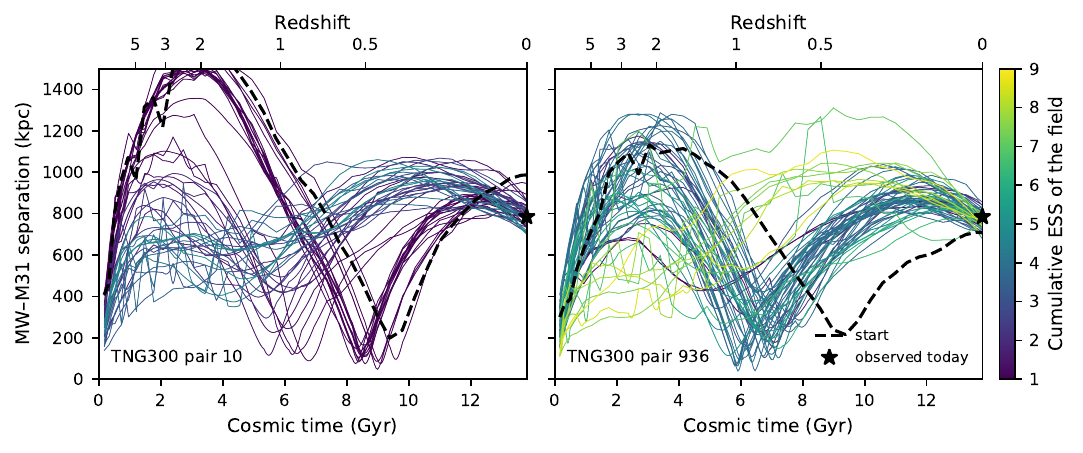}
    \caption{MW--M31 physical separation against cosmic time (redshift on the top axis) for the NUTS chains initialised from TNG300 pairs 10 (left, 48 draws) and 936 (right, every second of 111 draws), both with flow tracers included. Curves are coloured by the cumulative model effective sample size of the initial-condition field up to each draw (computed from the $|\cos T|$ autocorrelation of the integration time per transition, including burn-in, reaching 4.9 and 8.8 at the end, or 6.2 and 8.2 after burn-in). Orbits are reconstructed between \textsc{cola} steps from the integrator's momentum and LPT terms. The dashed curve shows the starting TNG300 orbit rerun in \textsc{cola}, and the star marks the observed separation today. Early draws retain a pericentre at $z\approx\numrange{0.4}{1.5}$, whereas the later draws have moved onto first approaches.}
    \label{fig:hmcorbits}
\end{figure*}

Within a few draws, the chains fit the observed separation and approach velocity while still keeping the past pericentre, showing that a second-approach orbit can satisfy the LG constraints. They reach log-likelihoods of $-26$ to $-13$ (with flow), comparable to the reference chains. The chains then migrate slowly onto first-approach orbits (shown for the with-flow runs in \cref{fig:hmcorbits}). The runs without flow tracers exit the past-pericentre class as well, demonstrating that the flow does not force the transition and that NUTS/HMC can move freely between orbit classes.

\section{The Gaia DR4 proper motions of M31 and M33}
\label{app:dr4}
This appendix analyses the DR4 data to obtain systemic proper motions for M31 and M33 and revisits GC26 whose main aim was demonstrating the performance of Gaia DR4. \Cref{tab:dr4} summarises the steps from their values to ours.

\begin{table*}[t]
    \caption{Systemic proper motions $(\mu_{\alpha*},\mu_\delta)$ of M31 and M33 (\si{\uasyr}), from the GC26 analysis to ours.}
    \label{tab:dr4}
    \centering
    \small\setlength{\tabcolsep}{4pt}\renewcommand{\arraystretch}{1.3}
    \begin{tabular}{lcccccc}
    \toprule
    & \multicolumn{3}{c}{M31} & \multicolumn{3}{c}{M33} \\
    & full & blue & red & full & blue & red \\
    \midrule
    GC26 & $19^{+2}_{-7}$, $-68^{+2}_{-17}$ & $34^{+7}_{-18}$, $-25^{+1}_{-41}$ & $34^{+8}_{-17}$, $-56^{+21}_{-10}$
         & $67^{+4}_{-4}$, $9^{+3}_{-6}$ & $64^{+18}_{-2}$, $12^{+8}_{-12}$ & $71^{+11}_{-9}$, $6^{+14}_{-5}$ \\
    GC26 method, reproduced & 18, $-89\pm5$ & 34, $-28$ & 37, $-41$ & 67, 10 & 67, 14 & 68, 9 \\
    foreground modelled, no $S$ cut & $36\pm2$, $-23\pm2$ & $34\pm3$, $-23\pm3$ & $42\pm5$, $-19\pm5$ & $69\pm2$, $14\pm2$ & $68\pm3$, $15\pm3$ & $70\pm5$, $18\pm5$ \\
    $+$ harmonic zero point & $35\pm2$, $-26\pm2$ & $34\pm3$, $-26\pm3$ & $41\pm5$, $-22\pm5$ & $53\pm2$, $13\pm2$ & $52\pm3$, $14\pm3$ & $54\pm5$, $17\pm5$ \\
    this work & \multicolumn{3}{c}{$32.5\pm2.6$, $-28.0\pm2.7$} & \multicolumn{3}{c}{$55.1\pm3.8$, $14.1\pm5.4$} \\
    \bottomrule
    \end{tabular}
    \tablefoot{The blue and red columns use the colour--magnitude selections of GC26. Row 2 reproduces the GC26 sample ($S>0.01$). Rows 3 and 4 apply our foreground model to all stars in the GC26 colour selections without a cut on $S$, using either the GC26 \ang{2.5} quasar mean (row 3) or our harmonic zero point (row 4), with statistical errors only. Row 5 gives our adopted analysis restricted to the quasar-calibrated colour range, including all error terms. The GC26 row lists their \numrange{16}{84} per cent statistical ranges.}
\end{table*}

\subsection{The GC26 measurement}
GC26 select candidate members of M31 and M33 with a supervised classifier. It takes eleven input features from Gaia, namely the G, BP and RP magnitudes, the positions, and the parallax and the proper motions with their errors, and gives a score $S$ between 0 and 1. For the systemic motion measurement they keep the stars with $S>0.01$ inside an ellipse around each galaxy (semi-axes $\ang{2}\times\ang{1}$ at position angle \ang{37} for M31 and $\ang{0.7}\times\ang{0.5}$ at \ang{25} for M33). They bin these stars on a square grid of $40\times40$ bins in orthographic coordinates centred on each galaxy, over $|x|,|y|<\ang{2}$ for M31 and $<\ang{1}$ for M33, and take the median proper motion in each bin with more than 25 (M31) or 10 (M33) stars. From each bin they subtract a local quasar zero point. Their text describes it as the median proper motion of CRF4 quasars within about 2.5 arcmin, whereas their zero-point maps are averages over \ang{2.5}, which we assume was used. Switching between these quasar samples changes the M31 result by at most \SI{3}{\uasyr}. They then fit the bin medians with a thin disc rotating at $v(R)=v_0R/(R^2+r_0^2)^{1/2}$ with systemic proper motion $(\mu_{\alpha*},\mu_\delta)$, leaving the inclination, line-of-nodes position angle and $v_0$ free while fixing $r_0$. Errors are estimated by bootstrapping the stars.

For M31, they find $(19,-68)$\,\si{\uasyr}, which implies a tangential velocity of \SI{\sim190}{\kms} relative to the MW. GC26 also fit stars in two colour--magnitude boxes, a blue one (young massive stars) and a red one (red supergiants and bright giants), which give $\mu_\delta=-25$ and \SI{-56}{\uasyr} (\cref{tab:dr4}). Repeating their analysis on the public DR4 data, we recover their published sample exactly, as well as their M33 values and blue M31 values to a few \si{\uasyr}. For the full M31 sample we obtain $\mu_\delta=-89\pm5$\,\si{\uasyr} instead of the \SI{-68}{\uasyr} quoted in their results section or the \SI{-80}{\uasyr} quoted in the caption of their Fig.~2. We did not find the origin of this difference, but the binned fit is unstable: changing only the bin size from \ang{0.2} to \ang{0.03} moves $\mu_\delta$ from $-105$ to \SI{-43}{\uasyr}. Most of this instability comes from the foreground discussed below, since the bin size determines how many of the sparse, foreground-rich bins in the outer disc pass the 25-star minimum. Randomly removing stars according to their fitted foreground probability reduces the range to $-21$ to \SI{-10}{\uasyr}. Below we investigate two issues with this measurement: Milky Way foreground stars contaminating the M31 sample and the quasar zero point of M33.

\begin{figure*}[t]
    \centering
    \includegraphics[width=\textwidth]{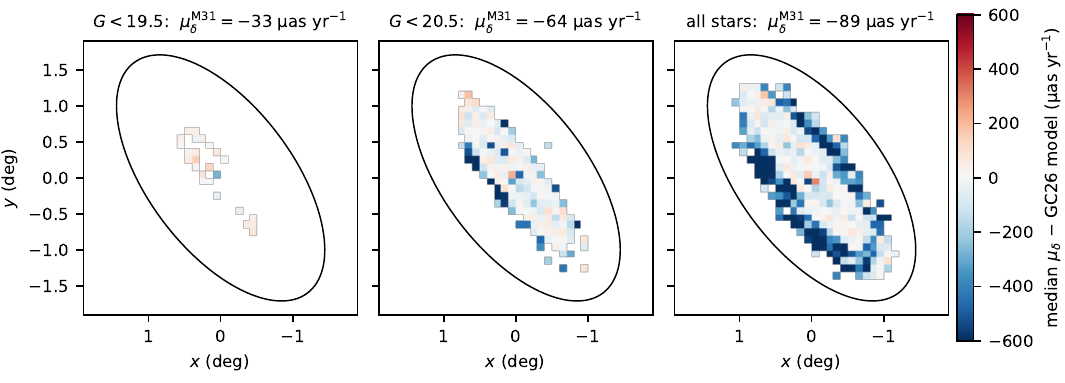}
    \caption{Median $\mu_\delta$ of the GC26 M31 sample ($S>0.01$) in their fitting bins (bins with more than 25 stars), relative to their disc model, for stars brighter than $G=19.5$ (left) and $G=20.5$ (middle) and for all stars (right). Each panel gives the systemic $\mu_\delta$ that the GC26 recipe fits to that sample. The ellipse is the GC26 selection region.}
    \label{fig:dr4contam}
\end{figure*}

\subsection{Milky Way foreground in the M31 sample}
\begin{figure}[t]
    \centering
    \includegraphics[width=\columnwidth]{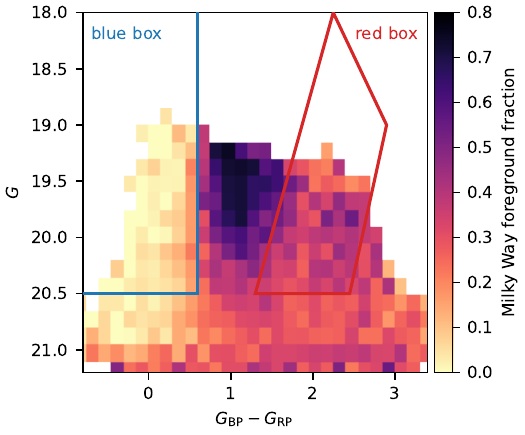}
    \caption{Fraction of Milky Way stars among the GC26 M31 sample ($S>0.01$, inside the ellipse) across the colour--magnitude diagram, in bins with more than 25 stars. In each bin the fraction is fitted to the proper motions, with M31 and the stars outside the ellipse at the same colour and magnitude as the two components. Outlines: the GC26 blue and red selection boxes.}
    \label{fig:dr4cmd}
\end{figure}

\Cref{fig:dr4contam} shows the median $\mu_\delta$ of the GC26 M31 stars in their bins, relative to their disc model, for three magnitude limits. Towards the edge of the disc, where M31 thins out, many bins are offset by several hundred \si{\uasyr} towards negative $\mu_\delta$, the direction in which the Milky Way stars in this field move. These offsets grow as fainter stars are included, and so does the fitted systemic motion, from $\mu_\delta=-33$ to \SI{-89}{\uasyr}.

The offsets come from Milky Way stars that pass the membership cut. The classifier takes the measured proper motions as input, and its training set was a region of a UMAP embedding of the Gaia observables, so $S>0.01$ keeps Milky Way stars whose measured proper motions happen to lie close to that of M31. At faint magnitudes, where the measurement errors are large, many more foreground stars scatter into this region. They lie mostly on the negative-$\mu_\delta$ side of M31 and pull the bin medians that way, most strongly in the outer disc, where they make up a large fraction of the stars. A stricter cut on $S$ does not solve the issue: when increasing the threshold, the fitted $\mu_\delta$ keeps changing up to $S>0.999$, showing no convergence.

\Cref{fig:dr4cmd} shows where these stars lie in the colour--magnitude diagram. In each bin we fit the proper motions of the $S>0.01$ stars as a mixture of M31 and of the stars outside the ellipse at the same colour and magnitude. The blue box is nearly clean (7 per cent Milky Way stars), which is why its GC26 value is close to ours, but in the red box we find 35 per cent foreground, and 50 per cent between the boxes at $G<20.5$. To estimate the effect of these foreground stars on the proper motions, we refit their stars with a mixture model, where the foreground is included as one component (similar to  \cref{app:dr4ours}). When doing this, the same $S>0.01$ stars give $\mu_\delta$ between $-22$ and \SI{-25}{\uasyr} for every magnitude limit, and the disagreement between the full, blue and red samples is resolved (row 3 of \cref{tab:dr4}).

\subsection{The quasar zero point}
\label{app:dr4zp}
Gaia proper motions contain systematic errors that vary across the sky, with magnitude and with colour (through the effective wavenumber $\nu_{\rm eff}$ that Gaia uses in its astrometric solution). Quasars have no measurable proper motion, so they measure these errors. The largest part is a dipole on the whole sky, described by the $\ell=1$ vector spherical harmonics: a rotation of the reference frame and a glide, with three components each. In DR4 the glide, which is attributed to the acceleration of the Solar System, is $\vec g=(-0.13,-4.94,-3.11)\pm(0.20,0.14,0.16)$\,\si{\uasyr} in equatorial coordinates \citep{klioner2026}. In addition, the quasar field has correlated structure on degree scales with an amplitude of a few \si{\uasyr}.

GC26 correct for all of this with the mean proper motion of the quasars within \ang{2.5}. With only several hundred to about a thousand quasars, each with errors of \SIrange{250}{360}{\uasyr}, this mean is however noisy: for M33 it is $(-19.3\pm10.4,\,-3.1\pm8.9)$\,\si{\uasyr}. This uncertainty is larger than the statistical errors GC26 quote for M33 (\SIrange{3}{6}{\uasyr}) and is not included in them. We instead use a fit to the quasars of the whole sky (below), which is $(-2.6,-0.1)$\,\si{\uasyr} at M33. The difference of \SI{17}{\uasyr} in $\mu_{\alpha*}$ accounts for most of the difference between the GC26 value of M33 and ours (rows 3 and 4 of \cref{tab:dr4}).

We tested zero-point recipes by cross-validation. Each recipe was fitted to a random half of the quasars, and the error was measured through the mean product of the residual proper motions of each pair of quasars from the other half that is closer than \ang{1}. Since their individual measurement errors (the reported ones) are independent, this product is the variance shared by nearby stars (see also \citealt{lindegren2018,lindegren2021}). The most important correction is subtracting the dipole (the Solar System acceleration), which reduces this error from 4.3 to \SI{1.8}{\uasyr} per component. We furthermore fit vector spherical harmonics up to degree $\ell=10$ (as in \citealt{klioner2026}) to the 1.1 million quasars with $G\leq20.5$ passing our quality cuts, which reduces the error to \SI{1.4}{\uasyr}. To avoid the statistical uncertainty in the higher multipoles from adding extra noise to the correction, we multiply each harmonic coefficient by the Wiener filter $P_\ell/(P_\ell+\sigma^2)$. This lowers the error to \SI{1.3}{\uasyr}, and we use this to get our adopted zero point, $(-3.4,-1.5)$\,\si{\uasyr} at M31. In comparison, the recipe of \citet{wu2026dr4}, which is roughly an inverse-variance weighted mean within \ang{10}, also achieves \SI{1.3}{\uasyr}, but the recipe of GC26, which involves correcting by the unweighted mean of quasars within \ang{2.5}, gives an error of \SI{9.3}{\uasyr} due to the low-number statistics in combination with weighting uncertain proper motions of faint quasars equally to the better-measured bright quasars.

\subsection{Our analysis}
\label{app:dr4ours}
\begin{table}[t]
    \caption{Checks of our analysis (\si{\uasyr}).}
    \label{tab:dr4sys}
    \centering
    \footnotesize\setlength{\tabcolsep}{3pt}\renewcommand{\arraystretch}{1.1}
    \resizebox{\columnwidth}{!}{\begin{tabular}{lrrrr}
    \toprule
    & \multicolumn{2}{c}{M31} & \multicolumn{2}{c}{M33} \\
    & $\mu_{\alpha*}$ & $\mu_\delta$ & $\mu_{\alpha*}$ & $\mu_\delta$ \\
    \midrule
    \multicolumn{5}{l}{\emph{(a) Change of the result when one choice is altered}} \\
    \multicolumn{5}{l}{\quad\emph{foreground template}} \\
    only inner half of the annulus & $-0.2$ & $-0.3$ & $-0.1$ & $-0.1$ \\
    6 colour bins, gradient per bin & $-0.2$ & $+0.1$ & $-0.1$ & $+0.1$ \\
    \multicolumn{5}{l}{\quad\emph{member model}} \\
    disc orientation from H\,{\sc i} & $-0.2$ & $-0.1$ & $0.0$ & $-0.2$ \\
    disc without outer break & $-0.9$ & $+0.4$ & $0.0$ & $0.0$ \\
    only $R\leq30$ (M31), 8 (M33) kpc & $-1.0$ & $-1.3$ & $0.0$ & $+0.2$ \\
    membership independent of position$^a$ & $-0.2$ & $0.0$ & $+0.1$ & $+0.5$ \\
    heavy-tailed member errors$^b$ & $-0.5$ & $-0.2$ & $+0.1$ & $-0.5$ \\
    \multicolumn{5}{l}{\quad\emph{sample}} \\
    parallax cut at $5\sigma$ instead of $3\sigma$ & $-0.5$ & $+0.6$ & $+0.8$ & $+0.2$ \\
    crowded stars included & $0.0$ & $-0.3$ & $-1.5$ & $0.0$ \\
    narrower colour range, $\nu_{\rm eff}$ \numrange{1.39}{1.64}$^c$ & $+0.8$ & $+0.4$ & $-1.5$ & $-3.1$ \\
    wider colour range, $\nu_{\rm eff}$ \numrange{1.30}{1.70} & $+1.8$ & $+1.0$ & $-2.7$ & $-0.2$ \\
    GC26 cut $S>0.01$ imposed & $-5.5$ & $-0.4$ & $-0.1$ & $-0.4$ \\
    \multicolumn{5}{l}{\quad\emph{zero point}} \\
    quasar colour term subtracted & $-0.4$ & $-0.5$ & $-0.9$ & $-0.5$ \\
    glide instead of harmonic field & $+1.5$ & $+0.2$ & $+1.9$ & $+1.6$ \\
    \midrule
    \multicolumn{5}{l}{\emph{(b) Subsamples: fitted motion, and probability $p$ that they agree}} \\
    GC26 blue box, all $\nu_{\rm eff}$$^e$ & $34\pm3$ & $-25\pm3$ & $52\pm3$ & $14\pm3$ \\
    GC26 red box, all $\nu_{\rm eff}$ & $41\pm5$ & $-22\pm5$ & $54\pm5$ & $17\pm5$ \\
    other colours, all $\nu_{\rm eff}$ & $34\pm3$ & $-30\pm3$ & $53\pm5$ & $6\pm5$ \\
    \quad $p$ & 0.33 & 0.31 & 0.94 & 0.20 \\
    $\nu_{\rm eff}<1.39$ (red) & $30\pm7$ & $-26\pm8$ & $54\pm7$ & $21\pm7$ \\
    $1.39\leq\nu_{\rm eff}\leq1.64$ & $33\pm3$ & $-28\pm3$ & $54\pm5$ & $11\pm4$ \\
    $\nu_{\rm eff}>1.64$ (blue) & $32\pm4$ & $-29\pm5$ & $57\pm5$ & $17\pm5$ \\
    \quad $p$ & 0.91 & 0.92 & 0.89 & 0.36 \\
    $G<19$ & $35\pm3$ & $-31\pm3$ & $54\pm5$ & $18\pm4$ \\
    $G\geq19$ & $30\pm3$ & $-24\pm3$ & $57\pm4$ & $11\pm4$ \\
    \quad $p$ & 0.20 & 0.14 & 0.64 & 0.28 \\
    $G<20$ & $33\pm2$ & $-29\pm2$ & $56\pm3$ & $15\pm3$ \\
    $G\geq20$ & $29\pm6$ & $-24\pm6$ & $52\pm8$ & $11\pm7$ \\
    \quad $p$ & 0.47 & 0.50 & 0.64 & 0.65 \\
    inner half (by member weight) & $32\pm2$ & $-28\pm2$ & $56\pm4$ & $12\pm4$ \\
    outer half & $36\pm12$ & $-29\pm13$ & $54\pm5$ & $18\pm5$ \\
    \quad $p$ & 0.80 & 0.93 & 0.76 & 0.36 \\
    thirds in source density: lowest $p$$^d$ & 0.42 & 0.37 & 0.66 & 0.06 \\
    quadrants, 6 orientations: lowest $p$ & 0.25 & 0.14 & 0.64 & 0.17 \\
    \bottomrule
    \end{tabular}}
    \tablefoot{(a) Each row alters one choice of the adopted fit. The largest shifts arise when adding stars outside the calibrated colour range or imposing the $S$ cut (see text). $^a$Member fraction modelled as a logistic function of $R$, $G$ and $\nu_{\rm eff}$ instead of the Poisson process. $^b$Adding a second member component with three times larger errors. $^c$The central 98 per cent of the quasars. (b) Subsample fits with statistical errors only, fixing the remaining parameters at the adopted fit except $v_0$ for the colour subsamples. The $p$-values come from the $\chi^2$ of the subsamples about their weighted mean. $^d$Tested separately for $G<20$ and $G\geq20$. $^e$Without the $\nu_{\rm eff}$ restriction (matching row 4 of \cref{tab:dr4}).}
\end{table}
We do not make a cut on the classifier score $S$ provided by GC26 and instead jointly fit the members and the Milky Way foreground.

We start from all DR4 sources inside the GC26 ellipses on the sky. We keep stars with $G\leq20.5$ that pass the quality cuts of our quasar sample (\texttt{astrometric\_excess\_noise} $=0$, \texttt{ipd\_frac\_multi\_peak} $<2$, \texttt{ipd\_gof\_harmonic\_amplitude} $<0.2$, \texttt{blended} $=0$, reliable astrometry and $G$ photometry, $-1<G_{\rm BP}-G_{\rm RP}<2.5$, and a $5\sigma$ BP/RP flux-excess cut) and that have at most four (M31) or three (M33) other Gaia sources within $10''$, corresponding to the 99th percentile of the quasars. Requiring zero astrometric excess noise selects sources whose along-scan observations fit the single-star model without extra unmodelled scatter \citep{hernandez2026}, removing mildly perturbed blends whose scan-angle residuals would otherwise be absorbed as isotropic noise. More crowded stars have astrometry that the quasars do not calibrate. We also restrict to $1.35\leq\nu_{\rm eff}\leq\SI{1.70}{\micro\metre^{-1}}$, the colour domain populated by the Gaia-CRF4 quasars \citep[Fig.~2 of][]{klioner2026}. Within every 0.05-wide $\nu_{\rm eff}$ bin in this range, the quasars bound any colour dependence of the frame to better than \SI{2.3}{\uasyr}, whereas outside it the zero point is uncalibrated and stars lie at the edges of the chromaticity calibration \citep{hernandez2026}. Finally, we remove stars whose parallax differs from the distance of the galaxy by more than $3\sigma_\varpi$, which removes nearby foreground stars and only 0.3 per cent of the members. This leaves 17\,600 stars for M31 and 3\,088 for M33.

The proper-motion distribution of the foreground is taken from stars passing the same cuts in an annulus around each galaxy, from the ellipse out to \ang{4} (M31) or \ang{3} (M33), with satellite galaxies masked. We divide these stars into three bins of $G$ and four bins of $\nu_{\rm eff}$ and build a smoothed two-dimensional histogram of their proper motions in each bin, after subtracting a linear gradient of the mean foreground proper motion across the field (fitted per $G$ bin, up to \SI{80}{\uasyr} per degree). Each histogram is smoothed with a Gaussian whose width is fitted per $G$ bin. In the mixture model, the foreground surface density at each star's position is extrapolated linearly from the annulus in its bin and scaled by a free factor $c$.

The surface density of members in each $(G,\nu_{\rm eff})$ bin follows an exponential disc with an outer break, $\propto{\rm e}^{-R/h}/[1+(R/R_{\rm t})^8]$, where $R$ is the deprojected radius and the amplitudes and $h$ are free. Their proper motions follow the GC26 disc model with free systemic motion, inclination, position angle and $v_0$. The proper motion errors of each member are inflated by multiplying their covariance matrices by $k^2$, with $k=k_0\exp[k_1(G-20)](n/\bar n)^{k_n}$, where $n$ is the local density of Gaia sources, and an intrinsic dispersion $s$ is added, and with $k_0$, $k_1$, and $k_n$ as free parameters.

The positions of all stars form an inhomogeneous Poisson process whose rate is the sum of the member and foreground densities, and each star's proper motion is drawn from the member or the foreground distribution in proportion to the two densities at its position. The membership of each star is thus set by its position, magnitude and colour as well as by its proper motion. We maximise the posterior with NumPyro, using broad priors, and take the statistical errors from the curvature using the Laplace approximation.\footnote{We found no difference with full NUTS sampling, with the posterior widths agreeing to within the Monte Carlo error of NUTS, and within 2 per cent.} The fit finds $c=0.92$ (M31) and 0.92 (M33), so the annulus describes the foreground density inside the ellipse well, and $k_0=1.16$ and 1.14. About 4500 of the M31 stars and 2200 of the M33 stars are members.

The total uncertainty consists of four terms in quadrature: the statistical error (\SIrange{2.1}{3.1}{\uasyr}), the zero-point error (\SI{1.4}{\uasyr} for M31 and \SI{2.1}{\uasyr} for M33, larger for M33 because its field was scanned from a narrower range of directions), a colour-dependence term estimated from the shift when subtracting the extra $\ell=1$ quasar field in each 0.05-wide $\nu_{\rm eff}$ bin ($(0.4, 0.5)$\,\si{\uasyr} for M31 and $(0.9, 0.5)$\,\si{\uasyr} for M33), and, for M33 $\mu_\delta$ only, \SI{4}{\uasyr} for the intermediate-colour offset discussed below. Mock samples drawn from the fitted model and refitted are recovered with correctly sized errors and without significant bias (within \SI{0.5}{\uasyr} in all components). Because such mocks only test the model against itself, we also ran the full analysis on four empty fields without a galaxy, two \ang{4} from M31 and two \ang{3.8} from M33, each with its own annulus. The fit finds only \numrange{2}{15} ``members'' (compared with about 2200 in M33) and leaves their motion unconstrained (errors of \SIrange{25}{71}{\uasyr}). Injecting 2205 synthetic M33-like members with a known motion into the real stars of each empty field recovers the input motion consistently ($\chi^2=12.3$ for 8 degrees of freedom, with foreground-induced offsets within \SI{1.5}{\uasyr} on average and \SI{0.6}{\uasyr} at the foreground density of M31).

\subsection{Result}
We obtain $(\mu_{\alpha*},\mu_\delta)=(32.5\pm2.6,\,-28.0\pm2.7)$\,\si{\uasyr} for M31 and $(55.1\pm3.8,\,14.1\pm5.4)$\,\si{\uasyr} for M33, of which $(2.1,2.3)$ and $(3.1,3.0)$\,\si{\uasyr} are statistical, and where the zero-point systematic error has been derived with the method described in Battaglia et al. (in prep.). M31 differs from the proper motion of a radial orbit relative to the MW by $(-5.4,-7.3)$\,\si{\uasyr} with a significance of $3.0\sigma$. In velocity, this is $(v_\alpha,v_\delta)=(-20,-27)\pm(10,10)$\,\si{\kms} for $d=\SI{785}{\kpc}$ (or $(-22\pm10,\,-26\pm10)$\,\si{\kms} in the \SI{776}{\kpc} likelihood frame of \cref{fig:vtsky}). For M33 we obtain $(62,183)\pm(15,22)$\,\si{\kms} relative to the MW, \SI{127}{\kms} ($4.1\sigma$) from the maser value \citep{brunthaler2005} in $v_\alpha$.

\subsection{Comparison with the supergiant analysis of \citet{wu2026dr4}}
\label{app:dr4wu}
\citet{wu2026dr4} measure the DR4 systemic motions from 1713 (M31) and 1292 (M33) catalogued blue and red supergiants with $G<20$, after a parallax cut and an iterative proper-motion cut around the disc model, with the disc geometry and rotation curve fixed and the inverse-variance weighted mean proper motion of the CRF4 quasars within \ang{10} as the zero point. They obtain $(36.6\pm2.2,\,-24.9\pm2.3)$\,\si{\uasyr} for M31 and $(58.4\pm2.5,\,10.3\pm2.4)$\,\si{\uasyr} for M33, and find that the GC26 red-box offset in M31 $\mu_\delta$ disappears once foreground stars are removed. Their values minus ours are $(4.1,\,3.1)$ and $(3.3,\,-3.8)$\,\si{\uasyr}, with partly shared statistical errors since the bright supergiants are also among our members. The largest difference is in M31 $\mu_{\alpha*}$, largely because much of their red sample ($G_{\rm BP}-G_{\rm RP}\approx\numrange{1.7}{3.1}$) lies redder than our calibrated colour range; without that restriction our result is close to theirs (row 4 of \cref{tab:dr4} and \cref{app:dr4checks}). The formal error of their \ang{10} quasar mean does not include the residual spatially correlated field on scales below \ang{10}, which adds \SI{\approx0.9}{\uasyr} at M31 and \SI{\approx1.8}{\uasyr} at M33. Including it brings their total errors to $(2.3,\,2.5)$\,\si{\uasyr} for M31 and \SI{\approx3.0}{\uasyr} per component for M33.

\subsection{Checks}
\label{app:dr4checks}
\Cref{tab:dr4sys} lists how the result changes under alternative analysis choices, together with subsample fits split by colour, magnitude, radius, source density and position angle. All M31 subsamples agree with each other ($p\geq0.14$ across every split). Without the colour restriction, the GC26 red box shifts by $(7\pm5,\,3\pm6)$\,\si{\uasyr} relative to the blue box in M31 and by $(2\pm6,\,3\pm6)$\,\si{\uasyr} in M33. Apart from the zero point itself and the $S$ cut, no choice within the calibrated colour range moves M31 by more than \SI{1.3}{\uasyr}. Imposing the GC26 cut $S>0.01$ moves $\mu_{\alpha*}$ by \SI{-5.5}{\uasyr}. The step from row 4 to row 5 of \cref{tab:dr4} (M31 $\mu_{\alpha*}$ moving from 35 to \SI{32.5}{\uasyr}) comes from the colour restriction, as removing stars bluer than $\nu_{\rm eff}=1.70$ and redder than 1.35 shifts it by \SI{-2.8}{\uasyr}. For the bluest stars the quasars show a large frame offset ($+35\pm10$\,\si{\uasyr} in $\mu_{\alpha*}$), while for the reddest stars ($\nu_{\rm eff}<1.35$) the quasars are too sparse to calibrate the frame (\cref{tab:dr4sys}). Because stars outside $1.35\leq\nu_{\rm eff}\leq\SI{1.70}{\micro\metre^{-1}}$ lie outside the quasar-calibrated colour domain \citep[Fig.~2 of][]{klioner2026} and at the edges of the DR4 chromaticity model \citep{hernandez2026}, we leave them out rather than adding an ad hoc error term.

In M33, all tests pass except for one: within our calibrated colour range ($1.35\leq\nu_{\rm eff}\leq\SI{1.70}{\micro\metre^{-1}}$), the stars outside the GC26 blue and red boxes, which lie mainly at intermediate colours ($\nu_{\rm eff}\approx\numrange{1.42}{1.52}$) where \numrange{60}{70} per cent of the stars are Milky Way foreground, give $\mu_\delta=1\pm6$\,\si{\uasyr}, \SI{18}{\uasyr} lower than the blue box ($19\pm4$\,\si{\uasyr}; $p=0.02$ across the three CMD groups in the calibrated range, versus $p=0.20$ across all colours in \cref{tab:dr4sys}). At these colours the template seems to under-predict the wing of the foreground distribution near M33. However, finer colour bins or a separate gradient for each colour bin did not change this, so we add in quadrature \SI{4}{\uasyr} to the error of M33 $\mu_\delta$ (the part of the difference between the blue and the full sample that the statistical errors do not explain).

\end{appendix}

\end{document}